\pdfoutput=1
\documentclass[letterpaper,10pt]{article}
\usepackage{opticameet3}
\usepackage{cite}
\usepackage{amsmath,amssymb,amsfonts}
\usepackage{graphicx}
\usepackage{textcomp}
\usepackage{xcolor}
\usepackage{siunitx}
\usepackage{float}
\usepackage{caption}
\usepackage{subcaption}
\usepackage[colorlinks=true,bookmarks=false,linkcolor=black,citecolor=blue,urlcolor=blue]{hyperref}
\usepackage{multicol}
\makeatletter
\renewcommand\MEETtitle[1]{\LARGE \bf \hskip0.6pc \parbox{.92\textwidth}{ \noindent%
   \LARGE \bf \begin{center} #1 \end{center}\rm } \vskip.1in \rm\normalsize }
\renewcommand\MEETauthor[1]{\hskip0.6pc \parbox{.92\textwidth}{ \noindent%
   \normalsize \bf \begin{center} #1 \end{center}\rm } \vskip-1pc }
\renewcommand\MEETaddress[1]{\hskip0.6pc \parbox{.92\textwidth}{ \noindent%
   \footnotesize \it \begin{center} #1 \end{center}\rm }  \normalsize \vskip-.2cm }
\renewcommand\MEETemail[1]{\vskip-.3cm \parskip0pc\hskip0.6pc \footnotesize%
   \parbox{.92\textwidth}{\begin{center}\textit{#1}  \end{center} } \normalsize  \vskip-.2cm}
\let\title\MEETtitle \let\author\MEETauthor  \let\address\MEETaddress \let\email\MEETemail
\renewenvironment{abstract}%
{\vskip1pc\noindent\begin{center} \begin{minipage}{.92\textwidth} {\bf Abstract: \ } }
{  \  \copyright\, 2027 \hskip.05in The Author(s) \vskip1pt\hfil \end{minipage}\end{center}\normalsize\vskip-0.9pc}
\makeatother
\makeatletter
\def\ps@firstpage{%
  \let\@mkboth\@gobbletwo
  \let\@oddhead\@empty
  \def\@oddfoot{\hfil\footnotesize\textit{This is a preprint of a paper accepted at the Optical Fiber Communication Conference (OFC) 2027.}\hfil}%
  \let\@evenhead\@empty
  \let\@evenfoot\@oddfoot
}
\makeatother
\begin{document}
\thispagestyle{firstpage}
\vspace{-6mm}
\title{One-Shot Transfer of a Physics-Structured SOA Gain Model Across Bias Current and Temperature}

\vspace{-6mm}
\author{Agastya Raj\textsuperscript{(1)}, Ahmed Galib Reza\textsuperscript{(2)}, Tian Tian\textsuperscript{(1)}, Giacomo Borraccini\textsuperscript{(1)}, Liam~P.~Barry\textsuperscript{(2)}, Marco~Ruffini\textsuperscript{(1)}}
\vspace{-1mm}
\address{
\textsuperscript{(1)} School of Computer Science and Statistics, IRIS Research Group, Trinity College Dublin, Ireland\\
\textsuperscript{(2)} Radio and Optical Communications Laboratory, Electronic Engineering, Dublin City University, Ireland}
\vspace{-1mm}
\email{\href{mailto:rajag@tcd.ie}{\textcolor{blue}{Agastya.Raj@tcd.ie}}}

\vspace{-7mm}

\begin{abstract}
We experimentally validate a physics-structured SOA gain model that generalizes from a single measured spectrum across 20--65~\si{\celsius} and 300--900~mA, achieving 0.38~dB median error under diverse channel loadings, 3$\times$ below Gaussian process regression.
\end{abstract}
\vspace{-5mm}

\section{Introduction}
\vspace{-3mm}
Semiconductor optical amplifiers~(SOAs) now approach the gain, noise figure and saturation power of EDFAs at a fraction of the size and power, and are being considered for use in data centres to access, metro, 6G and non-terrestrial networks. The gain of an SOA depends strongly on the channel loading, the bias current and the chip temperature, making accurate modeling difficult~\cite{connelly_jqe01}. A shared carrier density saturates all channels together, while current and temperature change both the level and the shape of the gain spectrum. In practice, the gain, efficiency and noise figure are affected by SOA bias current, and the chip temperature follows the environment unless a thermoelectric cooler (TEC) holds it at a power cost; so a gain model must remain accurate wherever the amplifier operates.

Physical SOA models require device parameters that are laborious to measure~\cite{hafermann_ofc23}. Grey-box models achieve high accuracy from a few tens of measurements and capture the bias-current dependence~\cite{hafermann_ofc23,hafermann_jlt26}, but are validated only with all channels lit and do not consider temperature. Data-driven models based on Gaussian process regression~(GPR) predict the gain within 0.1~dB with bias current and temperature as inputs~\cite{yuan_ecoc26}. However, they learn from hundreds of measurements over a dense current--temperature grid, and their accuracy at unmeasured operating points is not reported. Transfer learning reduces this measurement cost for EDFAs~\cite{raj_ecoc23,wang_ofc23}, but has not been demonstrated for SOAs. Thus, an SOA gain model that transfers across both bias current and temperature under partial channel loading, with minimal measurement at the new operating point, is still missing.

In this paper, we present PhyTL, a physics-structured SOA gain model that transfers to an unseen bias current and temperature from a single measured spectrum, without retraining. PhyTL separates device terms, learned once, from nine operating-point parameters, which are fitted to one measured spectrum in 12.6~ms. We carry out gain measurements on a commercial 1550~nm SOA (SemiNex 14BF-287) with a 95$\times$50~GHz C-band ASE comb in the Open Ireland testbed~\cite{raj_ecoc23}, at 47 operating points over 20--65~\si{\celsius} and 300--900~mA, with 25,380 gain spectra across diverse channel loadings. Characterized at a single chip temperature, our model predicts the gain over 20--65~\si{\celsius} and 300--900~mA from one measured spectrum with a median error of 0.38~dB, 3$\times$ below GPR~\cite{yuan_ecoc26}.
\vspace{-3mm}

\section{Experimental Setup}
\begin{figure}[t]
\centering
\includegraphics[height=107.5pt]{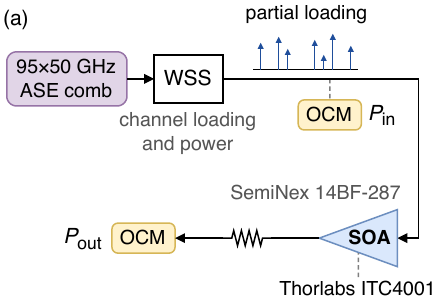}\hfill
\includegraphics[height=107.5pt]{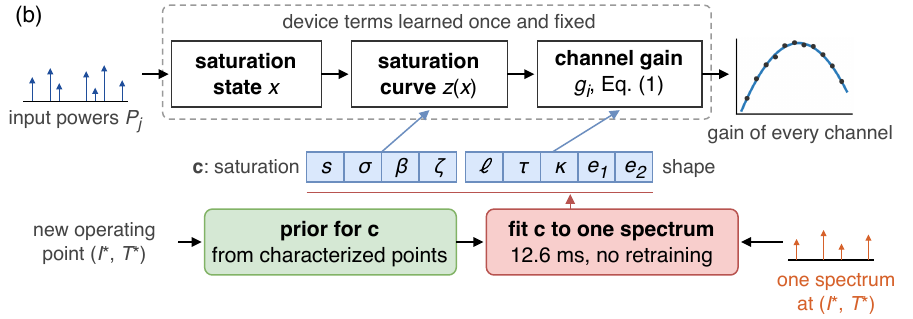}\\[1.2mm]
\includegraphics[width=\linewidth]{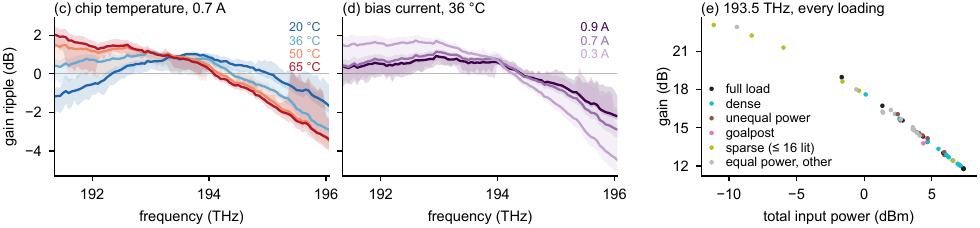}
\vspace{-8mm}
\caption{(a) Setup: WSS sets the channel loading and OCMs measure per-channel power into and out of the SOA. (b) PhyTL: fixed device terms, with nine operating-point parameters fitted to one measured spectrum. (c--d) Gain ripple (gain minus its mean) across chip temperature at 700~mA and across bias current at 36~\si{\celsius}: full load (lines) and 5th--95th percentile over all loadings (bands). (e) Gain at 193.5~THz against total input power, every loading at 36~\si{\celsius}/700~mA.}
\label{fig:setup}
\vspace{-8mm}
\end{figure}

\vspace{-2mm}
The setup in the Open Ireland testbed is shown in Fig.~\ref{fig:setup}(a). A 95$\times$50~GHz C-band ASE comb is fed to a WSS, which configures the channel loading and channel power by switching or attenuating slots individually. The SOA (SemiNex 14BF-287 with unsaturated gain of 36~dB) is driven by a Thorlabs ITC4001 in constant-current mode, its TEC setting the chip temperature. Two optical channel monitors~(OCMs) measure the per-channel power before and after the SOA. 

\textbf{Operating Points:} The chip temperature is set to [20, 28, 36, 43, 50, 57.5 and 65]~\si{\celsius} and the bias current to 300--900~mA in 100~mA steps, giving 47 operating points, measured one temperature at a time. The operating point is set through the ITC4001's USB interface, and each measurement starts once the output is stable. 

\textbf{Channel Loadings:} Each operating point is measured with a fixed set of 108 diverse channel loading configurations which include: single-channel loading, sparse channel loading (2--16 lit channels spread), random dense loadings, goalpost loadings (contiguous blocks of several channels), fully-loaded, all odd and all even channels. All configurations are measured across 5 different input power levels - both from equal channel powers and unequal channel powers with total input powers range from $-12.5$~dBm to $+7.3$~dBm. In total, the data set holds 25,380 gain spectra: 5,106 measurements for each 5 input power settings over each of the 47 operating points. 

\vspace{-3mm}
\section{Physics-Structured Gain Model and One-Shot Transfer}
\vspace{-2mm}
In an SOA, all channels share a single carrier density, so under homogeneous gain saturation the gain of every channel is set by one saturation state of the amplifier~\cite{connelly_jqe01,hafermann_ofc23}: at a given bias current and temperature, the gain of a channel follows the total input power for every loading (Fig.~\ref{fig:setup}(e)). A change in bias current or temperature does not alter this structure; it changes how much gain the carriers provide across the band and how strongly they saturate. We build PhyTL around this property, separating what is fixed for the device from what changes with the operating point (Fig.~\ref{fig:setup}(b)).

\textbf{Gain Model:} For a channel loading with per-channel input powers $P_j$, the saturation state is $x = 10\log_{10}\sum_j w_j P_j$, the total input power weighted by photon flux and a learned spectral weight $w_j$. Since the rate at which each wavelength depletes the carriers also changes with temperature, $\log w_j$ is modeled as linear in $T$. The model predicts the gain of channel $i$ at band position $u_i \in [-1, 1]$ as
\vspace{-3mm}
\begin{equation}
g_i = a_i + \mathbf{A}_i\mathbf{e} + \ell + \tau u_i + \kappa\,(u_i^2 - \tfrac{1}{3}) - b_i \exp(\beta + \mathbf{B}_i\mathbf{e})\, z, \qquad z = h\!\left((x - s)\exp(-\sigma)\right) + \zeta ,
\label{eq:gain}
\vspace{-3mm}
\end{equation}
\noindent where $a_i$ and $b_i$ are the small-signal gain and compression slope of channel $i$, $h$ is a monotone saturation curve, and $\mathbf{A}, \mathbf{B}$ (95$\times$2) are two lineshape directions with coordinates $\mathbf{e} = (e_1, e_2)$. These device terms are learned once and kept fixed, and by construction the predicted gain of every channel decreases with input power, as the physics requires. A small residual network (12$\to$64$\to$64$\to$1) on loading features, also fixed, captures the residual ripple.

\textbf{Operating-Point Parameters:} The operating point enters the model through nine parameters $\mathbf{c} = (s, \sigma, \beta, \zeta, \ell, \tau, \kappa, e_1, e_2)$. The first four describe the saturation curve (its position, stretch, slope and offset), which changes as the carrier density and the saturation power change. The last five describe the shape of the gain spectrum (its level, tilt, curvature and two lineshape coordinates), which changes as the gain peak moves with current and temperature. This separation is the key enabling factor of our model: since the device terms are shared by all operating points, transferring the model to a new bias current and temperature only requires these nine parameters, rather than a new characterization. We train the device terms jointly with one set of operating-point parameters per characterized operating point, using the Adam optimizer for 2,000 steps with a Huber loss (0.05~dB) over the lit channels.

\textbf{One-Shot Transfer:} At a new operating point, we estimate the nine parameters from one measured spectrum in two steps. First, since the parameters of the characterized operating points vary smoothly with bias current and temperature, we predict them at $(I^*, T^*)$ by a ridge regression in $I$, $T$ and $I^2$; when all characterized points share one temperature, the gain level takes a nominal slope of $-0.15$~dB/\si{\celsius}, the peak-gain drop of a bulk InGaAsP SOA~\cite{kumar_photonics14}. Second, a maximum a posteriori fit corrects this prior with the measured spectrum, weighing the two by the prior's leave-one-out uncertainty. In this way, a fully loaded spectrum determines all nine parameters, while a sparse spectrum updates only what it measures and leaves the rest to the prior. Six parameters enter Eq.~(\ref{eq:gain}) linearly and are solved in closed form, and the other three take a few Gauss--Newton steps, so the transfer takes 12.6~ms on one CPU thread.

\begin{figure}[t]
\vspace{-4mm}
\centering
\includegraphics[width=0.96\linewidth]{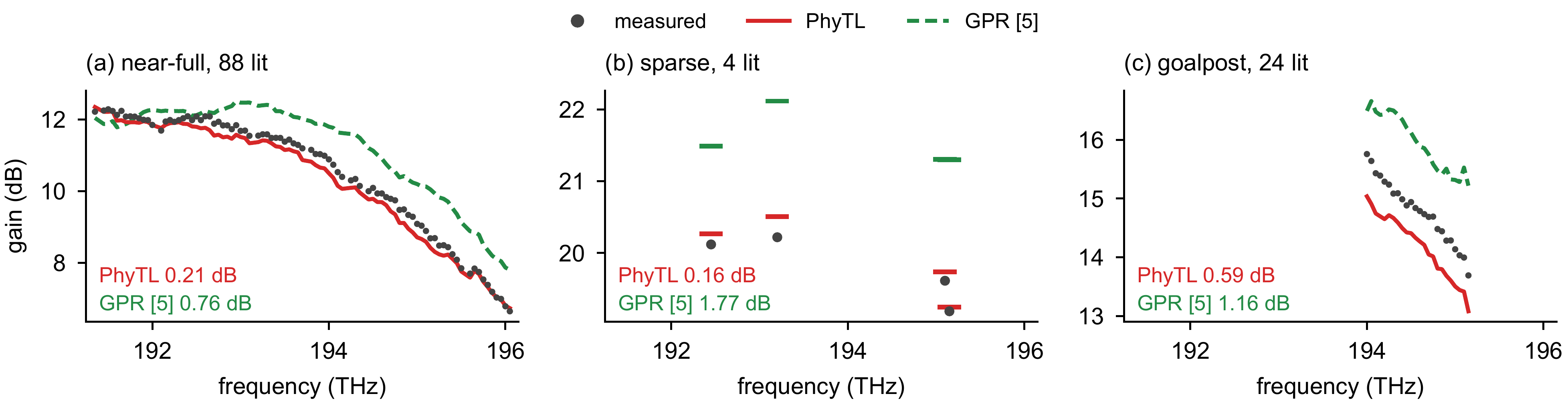}\\[0.2mm]
\includegraphics[width=0.96\linewidth]{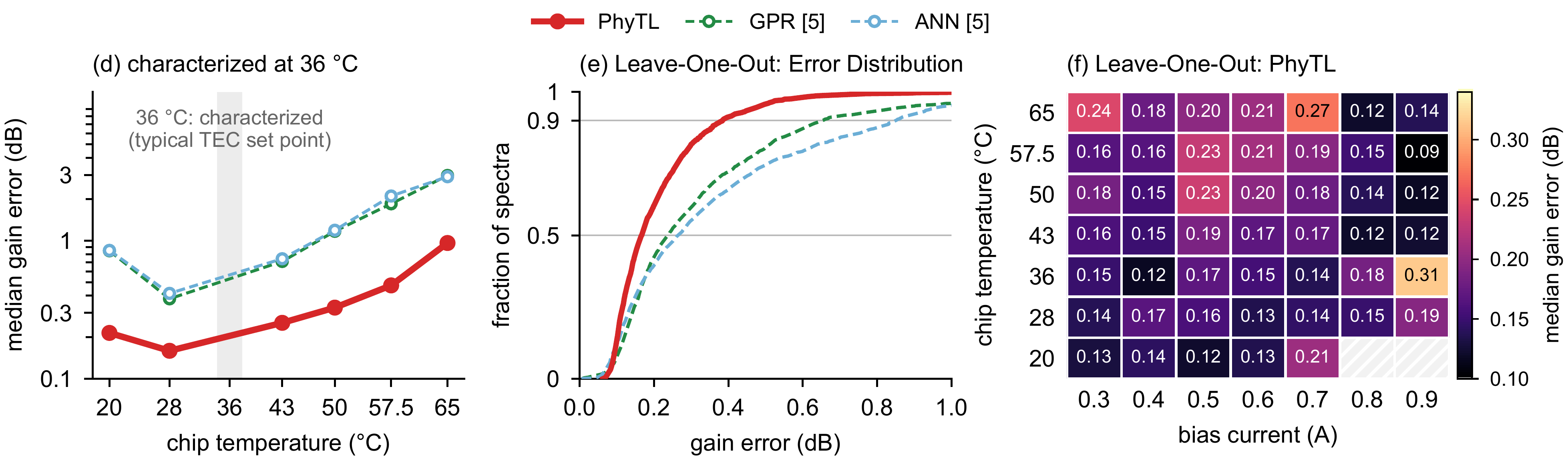}
\vspace{-3mm}
\caption{Transfer to unseen operating points from one measured spectrum. \textbf{Transfer Across Temperature}, characterized at 36~\si{\celsius}: (a)--(c) gain at 50~\si{\celsius}/0.7~A for three channel loadings, with each model's mean absolute error; (d) error at every other temperature. \textbf{Leave-One-Out}, each point predicted from all the others: (e) error distribution over all spectra; (f) PhyTL at every operating point (hatched: beyond the TEC limit).}
\label{fig:results}
\vspace{-8mm}
\end{figure}

\vspace{-4mm}
\section{Results}
\vspace{-2mm}
\textbf{Evaluation Method:} We compare PhyTL with GPR and an artificial neural network (ANN), which take the bias current and temperature as inputs and predicts the gain at a new operating point directly~\cite{yuan_ecoc26}. All models are trained on the same spectra, and at each test point, one of its spectra is used for transfer with the models predicting the gain of the other loadings of that point. We evaluate two settings: \textbf{Transfer Across Temperature} -- characterized at 36~\si{\celsius}, a typical TEC set point, and tested over all held-out operating points (every bias current and temperature other than 36~\si{\celsius}), and \textbf{Leave-One-Out}: which aims to evaluate the overall transferability of PhyTL across each $(I^*, T^*)$ operating points, predicted by model trained on all other points. 

\textbf{Transfer Across Temperature:} Fig.~\ref{fig:results}(a--c) shows PhyTL transferred from 36~\si{\celsius} to 50~\si{\celsius}/700~mA with one measured spectrum. PhyTL follows the measured gain under all the three channel loadings, while GPR misses the shape of the spectrum toward high frequencies. Fig.~\ref{fig:results}(d) extends this to every other temperature. PhyTL stays below 0.35~dB over 20--50~\si{\celsius}, while GPR and the ANN degrade quickly away from 36~\si{\celsius} and reach about 3~dB at 65~\si{\celsius}, against 0.97~dB for PhyTL. Above 50~\si{\celsius} every model degrades, as the gain spectrum moves furthest from its shape at 36~\si{\celsius}, but PhyTL outperforms still. We attribute this to the structure of the model: one spectrum sets the nine operating-point parameters, and with them the gain of every channel under every loading.

\textbf{Leave-One-Out:} Fig.~\ref{fig:results}(e) shows the error distribution over all spectra: the curve of PhyTL lies to the left of both baselines throughout, with 90\% of errors below 0.4~dB, against 0.65~dB for GPR and 0.85~dB for the ANN. Fig.~\ref{fig:results}(f) shows that this accuracy is consistent across the grid: the median error stays between 0.09 and 0.31~dB at all 47 operating points, 0.18~dB on average, including the extremes of bias current and temperature. We also evaluated transfer-learning versions of both baselines, the ANN fine-tuned on the measured spectrum~\cite{raj_ecoc23} and, as a new extension, the GPR retrained with it; However, they provided no further gains and are omitted for clarity.

\vspace{-4mm}
\section{Conclusions}
\vspace{-2mm}
In this paper, we present PhyTL, a physics-structured SOA gain model that transfers to new bias currents and temperatures from a single measured spectrum, without retraining. Characterized at a single chip temperature, PhyTL predicts the gain under diverse channel loadings over 20--65~\si{\celsius} and 300--900~mA with a median error of 0.38~dB, 3$\times$ below GPR and an ANN. Over all 47 operating points, in leave-one-out evaluation, its median error is 0.18~dB, offering an SOA gain model that follows the amplifier's operating point wherever it is deployed.
\vspace{-3mm}

\section*{Acknowledgments}
\vspace{-2mm}
Work supported by Research Ireland grants 18/RI/5721 (OpenIreland), 22/FFP-A/10598 (Twilights), 23/RC/13506 (RINN AI) and 23/RC/12219 (RINN Semiconductor).
\vspace{-3mm}

\begin{multicols}{2}

\end{multicols}

\end{document}